\documentclass[unboldcaption,main=USenglish]{asmeconf}

\usepackage{xcolor}
\usepackage{placeins}

\ConfName{Proceedings of the ASME 2027 22nd International\linebreak
          Manufacturing Science and Engineering Conference}
\ConfAcronym{MSEC2027}
\ConfDate{June 21--25, 2027}
\ConfCity{Corvallis, Oregon}

\PaperNo{MSEC2027-XXXX}

\title{Modeling Macrosegregation in Dissimilar-Metal Welding and Additive Manufacturing with CALPHAD Thermodynamics}

\SetAuthors{%
	Rakibul Islam Kanak\affil{1},
	Zhengtao Gan\affil{1}\CorrespondingAuthor{zhengtao.gan@asu.edu}
	}

\SetAffiliation{1}{School of Manufacturing Systems and Networks, Arizona State University, Mesa, AZ, USA}

\begin{document}

\maketitle

\begin{abstract}

\upshape Multi-metal additive manufacturing (AM) and dissimilar-metal welding join metals such as Cu and steel, where incomplete mixing in the melt pool determines the interface composition. A previous study of a Cu\textendash steel dissimilar gas tungsten arc weld found a Fe-rich peninsula protruding from the steel side and an irregular Cu-rich beach along the Cu side. It was hypothesized that liquid steel carried into weld liquid below the steel liquidus freezes before it mixes. Meanwhile, weld liquid pushed into the colder unmixed Cu layer freezes as intrusions, leaving the irregular beach. However, this mechanism has not been tested by a melt-pool-scale thermal-fluid model. We simulate this weld in a quasi-two-dimensional plan view with our in-house solver PHOENIX. The model solves heat transfer, Marangoni flow, and Fe species transport, with the Cu\textendash Fe liquid fraction computed by the CALculation of PHAse Diagrams (CALPHAD) method. To minimize numerical diffusion, we first benchmark nine advection schemes against analytical solutions. The first-order upwind scheme smears sharp composition fronts, whereas interface-sharpening schemes make smooth profiles artificially sharp. WENO5-Z with flux-corrected transport keeps both close to the analytical solutions. With this scheme, we simulate the weld with the measured Marangoni stress and with the stress reduced to 1\textendash 10\% by O and S, at a constant travel speed and with forward jumps of the hand-held torch. Behind the arc, the weld liquid cools below the Fe liquidus (1811 K) within 1.2 mm, so steel carried away from the steel side can freeze before it mixes. We quantify this competition by a mixing number and a dimensionless superheat of the steel-side liquid. As the Marangoni stress rises from 1 to 100\%, the mixing number rises from 8 to 125, whereas the superheat falls from 2.1 to 0.9, since the stronger flow cools the steel side. A steady Fe-rich peninsula forms with 10\% Marangoni stress. The steel-side liquid is then about 165 K above the Fe liquidus, cooler than with 1\% Marangoni stress, and swept steel freezes before it mixes. With 1\%, the hot steel mixes where it melted. With the full stress, the flow mixes it before it freezes. Forward arc jumps form a Fe-rich peninsula of about the same size, so they are not required for it. These results suggest that a Fe-rich peninsula forms within a window of flow strength, and that O and S weakened the Marangoni stress in the measured weld. A Cu-rich beach forms in all cases, consistent with the unmixed Cu layer of the hypothesized mechanism.

\end{abstract}

\section{Introduction}

\begin{figure*}[!t]
\centering
\includegraphics[width=\textwidth]{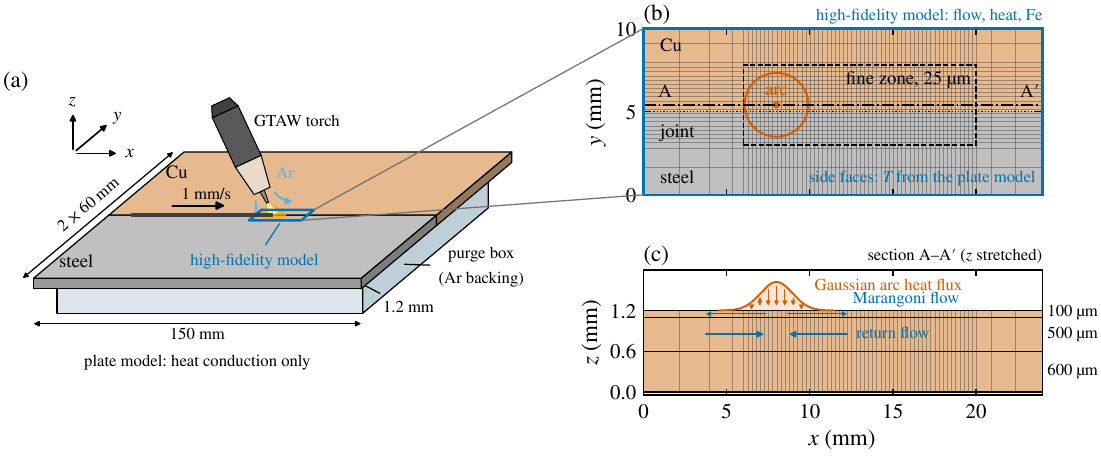}
\caption{Quasi-2D weld model. (a) 3D view of the two sheets on the Ar purge box, with the GTAW torch and its Ar shielding (thickness stretched). Only heat conduction is solved in the whole sheets (plate model); flow, heat, and Fe transport are solved in the small domain around the pool (high-fidelity model, blue box). (b) Plan view of the high-fidelity domain with the fine zone, the joint, and the arc ($r_b = 1.92$\,mm), 0.41\,mm into the Cu as in all cases; the plate model supplies the temperature on its side faces. The thin lines in (b) and (c) show every tenth grid line: uniform 25\,\textmu m cells in the fine zone and graded cells outside it. (c) Section A--A$'$ along the arc path (thickness stretched): three graded cells over the sheet thickness, with the Marangoni flow in the top cell and the return flow below it.}
\label{fig:setup}
\end{figure*}

Multi-metal additive manufacturing (AM) joins dissimilar metals such as steel and Cu in one part~\cite{samad2025,nazir2023}. The properties of such parts are limited by the interface where the metals melt, mix, and solidify together. However, mixing in the melt pool is often incomplete, leading to stratified segregation~\cite{zhang2026formation}, deviations from the design composition~\cite{pasiowiec2025}, and cracks near the interface~\cite{griffis2025}. Several models of this mixing have been developed~\cite{chianese2023,chouhan2026}, but they have been validated mainly against melt pool shape, or against composition only qualitatively~\cite{samad2025}.

Dissimilar-metal fusion welding shows the same problem in a simpler, well-characterized form. Soysal et al.~\cite{soysal2016} welded Cu to low-carbon steel by gas tungsten arc welding (GTAW) and found an unmixed Fe-rich peninsula protruding from the steel side into the weld metal and an irregular Cu-rich beach along the Cu side. They explained both features by the difference between the liquidus of the mixed weld metal, about 1698\,K, and the liquidus temperatures of the two base metals. Since the weld-metal liquidus is about 110\,K below the steel liquidus (1811\,K), the weld pool stays liquid at temperatures where steel is solid. Liquid steel that the flow carries backward from the steel side into this cooler weld liquid therefore freezes before it mixes, forming the Fe-rich peninsula. Conversely, since the weld-metal liquidus is about 340\,K above the Cu liquidus (1358\,K), the Cu next to the weld melts but stays below the weld-metal liquidus, forming an unmixed liquid Cu layer. Weld liquid pushed into this layer therefore freezes as intrusions, and the remaining Cu solidifies as an irregular Cu-rich beach. Similar features occur in other Cu--steel welds~\cite{tanmay2024,peng2024} and in other material combinations, such as high-entropy alloy to 316 steel~\cite{shen2025}. However, this hypothesized mechanism was inferred from phase diagrams and micrographs and has not been tested by a melt-pool-scale multiphysics simulation.

Two limitations of current melt-pool-scale thermal-fluid models prevent such a test. First, most models interpolate the solidus and liquidus linearly between the pure metals~\cite{chouhan2026,chianese2023}, whereas the Cu--Fe liquidus at the weld-metal composition lies more than 100\,K above this line~\cite{soysal2016}. Coupling the flow with the CALculation of PHAse Diagrams (CALPHAD) method has been shown to be necessary to predict measured segregation in powder-bed fusion with in-situ alloying~\cite{zhang2026formation,sang2024}. It is equally important for interpreting macrosegregation in dissimilar-metal fusion welds such as Cu\textendash steel, where the peritectic and a freezing range of up to 400 K determine where the metals solidify. Second, since composition is transported almost entirely by flow, the numerical diffusion of the advection scheme can dominate. The first-order upwind scheme introduces a numerical diffusivity that can exceed typical liquid-phase mass diffusivities by more than two orders of magnitude~\cite{bidadi2014}. Higher-order schemes reduce this error in casting models~\cite{rady2010,bidadi2014}. Although several dissimilar-metal weld and deposition models have been developed~\cite{wu2018,hejripour2019,esfahani2015,huang2020,bahrami2015,gan2017}, unquantified numerical diffusion of the composition field artificially homogenizes the composition profile and erases thin unmixed features such as the Fe-rich peninsula.

In order to test the hypothesized mechanism of Soysal et al.~\cite{soysal2016} for the formation of the Fe-rich peninsula and Cu-rich beach in Cu\textendash steel welding, we simulate their weld with a quasi-two-dimensional (quasi-2D) model (Fig.~\ref{fig:setup}) in PHOENIX (Process-resolved Hybrid Omniphysics Engine for Nonlinear In-situ X-evolution), our in-house multiphysics solver, with CALPHAD-based thermodynamics. The model solves heat transfer, fluid flow, and Fe species transport, with the heat source chosen to match the measured weld width. We examine (1) which advection scheme preserves thin unmixed layers without artificially sharpening mixed metal, (2) whether the Fe-rich peninsula and Cu-rich beach form with the full measured Marangoni stress and when it is reduced to 1\textendash 10\% of that value by O and S, and (3) whether forward jumps of the hand-held torch supply unmixed steel that freezes as a Fe-rich peninsula.

\section{Materials and Methods}

\subsection{Experimental setup}

\begin{figure}[!htb]
\centering
\includegraphics[width=\columnwidth]{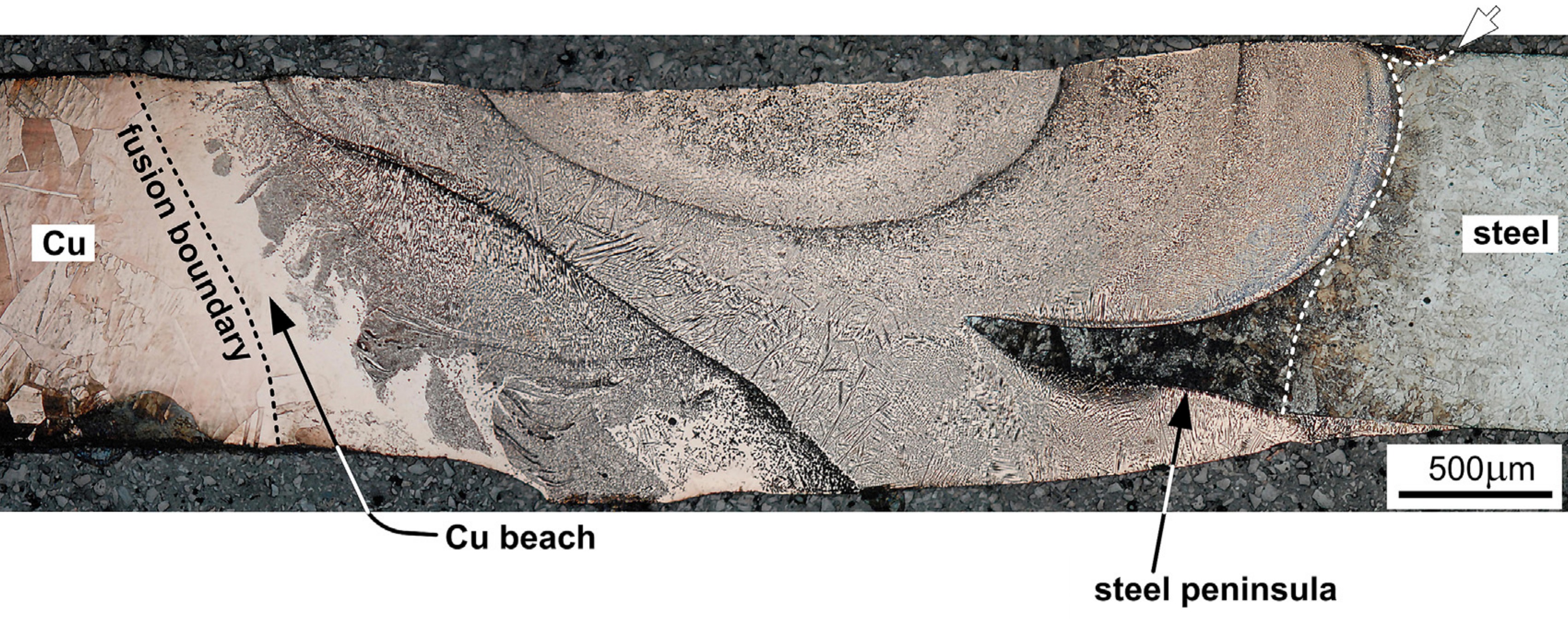}
\caption{Transverse cross-section of the Cu-to-steel GTA weld, with the Cu side on the left and the steel side on the right. The unmixed Cu-rich beach lines the Cu side, and the Fe-rich peninsula protrudes from the steel side into the weld metal. In the image they are labelled ``Cu beach'' and ``steel peninsula''. Reproduced from Soysal et al.~\cite{soysal2016}.}
\label{fig:soysal}
\end{figure}

In the experiment~\cite{soysal2016}, sheets of 99\% Cu and low-carbon steel, 1.2\,mm thick, 60\,mm wide, and 150\,mm long, were butt-welded by manual GTAW without filler metal. The weld was made at 60\,A (direct current, electrode negative) and about 1\,mm/s, with the electrode offset 1.5\,mm toward the Cu. Electron probe microanalysis (EPMA) along a line across the weld cross-section measured the Cu-rich beach, the bulk weld metal (22\textendash 50 wt\% Fe), and the Fe-rich peninsula. Fig.~{\ref{fig:soysal}} shows both features on the transverse cross-section of the weld.

\subsection{Governing equations}

The melt pool is assumed to be an incompressible Newtonian liquid in a fixed-grid mixture formulation covering the solid, mushy, and liquid regions:
\begin{equation}
\nabla\cdot\mathbf{u} = 0, \label{eq:mass}
\end{equation}
\begin{equation}
\begin{split}
\rho\left(\frac{\partial\mathbf{u}}{\partial t} + \mathbf{u}\cdot\nabla\mathbf{u}\right) &= -\nabla p + \nabla\cdot\left[\mu_\mathrm{eff}\left(\nabla\mathbf{u} + \nabla\mathbf{u}^{T}\right)\right]\\
&\quad - S\,\frac{180\,\mu}{K_0}\frac{(1-f_L)^2}{f_L+\delta}\,\mathbf{u} + \mathbf{F}_b + \mathbf{J}\times\mathbf{B},
\end{split} \label{eq:momentum}
\end{equation}
where $\mathbf{u}$ is the velocity, $p$ the pressure, $\rho$ the density, $\mu$ the liquid viscosity, $f_L$ the liquid mass fraction, $K_0$ the permeability constant, and $\delta = 10^{-3}$ a small constant that avoids division by zero. The third term is the Darcy resistance of the mushy zone{\cite{voller1987}}, as implemented in PHOENIX. $\mathbf{F}_b$ is the thermal and solutal buoyancy, the latter from the measured density of liquid Fe--Cu~\cite{brillo2006}, and $\mathbf{J}\times\mathbf{B}$ is the Lorentz force of the arc current~\cite{kou1985}. Owing to the wide solidification range of Fe--Cu alloys (up to about 400\,K), much of the pool is semi-solid, and the crystals do not form a rigid network at once. The mushy zone is therefore treated by a hybrid slurry--sponge model~\cite{oldenburg1992,chang1996}. Below the coherency solid fraction $f_{s,\mathrm{cr}} = 0.05$, the crystals move with the liquid, and above it the mushy zone is a porous sponge that damps the flow. In fusion welds, grains grow epitaxially from the fusion boundary as columnar dendrites attached to the base metal{\cite{kou2003}}, so the mushy zone becomes rigid at a small solid fraction. A low coherency solid fraction, $f_{s,\mathrm{cr}} = 0.05$, is therefore used, and it is treated as a calibration parameter of the model. A smooth cubic step $S$, rising from 0 to 1 over $f_{s,\mathrm{cr}} \pm 0.03$, switches between the two by multiplying the Darcy term. In the slurry, the viscosity rises with the solid fraction $f_s = 1 - f_L$ as
\begin{equation}
\mu_\mathrm{eff} = \mu\left[1 - \frac{f_s(1 - S)}{0.3}\right]^{-2}, \label{eq:viscosity}
\end{equation}
where 0.3 is the packing limit.

The Fe mass fraction $C$ (1 for steel, 0 for Cu) is conserved as
\begin{equation}
\frac{\partial C}{\partial t} + \nabla\cdot(\mathbf{u}C) = \nabla\cdot\left(f_L D_m \nabla C_L\right), \label{eq:species}
\end{equation}
where $C_L$ is the Fe mass fraction of the liquid, $D_m$ is the liquid diffusivity, and the factor $f_L$ limits diffusion to the liquid between the crystals.

The surface tension gradient at the top surface drives thermal and solutal Marangoni flow,
\begin{equation}
\mu\,\frac{\partial\mathbf{u}_s}{\partial z} = f_M\,\nabla_s\sigma(C, T), \label{eq:marangoni}
\end{equation}
where $\mathbf{u}_s$ is the surface velocity, $\nabla_s$ the gradient along the surface, $T$ the temperature, and $\sigma(C, T)$ the surface tension. It is built from measurements on liquid Fe--Cu. Its value at 1893\,K against composition is taken from Nogi et al.~\cite{nogi1991}. The temperature coefficient $\partial\sigma/\partial T$ is taken from Brillo and Egry~\cite{brillo2005} and equals $-2.34\times10^{-4}$\,N/m\,K for Cu and $-3.97\times10^{-4}$\,N/m\,K for Fe. Since $\partial\sigma/\partial T$ is negative at all compositions, the surface flow runs outward from the hot pool center. The factor $f_M$ scales the Marangoni stress. A value of $f_M = 1$ corresponds to the measured $\sigma$ of alloys free of O and S, and smaller values represent the weaker gradients that these surface-active elements can cause. Since the Cu contains 0.04\,wt\% O~\cite{soysal2016} and the S content of the steel is not reported, the strength of this effect is uncertain. Therefore, $f_M$ is varied from 0.01 to 0.1 (Sec.~\ref{sec:cases}). The value 0.01, a 100-fold weaker gradient, is an extreme case, since O and S typically change $\partial\sigma/\partial T$ by a factor of a few{\cite{sahoo1988}}. The factor $f_M$ represents the weaker gradient caused by O and S, but not the reversal of $\partial\sigma/\partial T$ that they can cause at lower temperatures~\cite{sahoo1988}.

\subsection{CALPHAD thermodynamics}

\begin{figure}[!htb]
\centering
\includegraphics[width=\columnwidth]{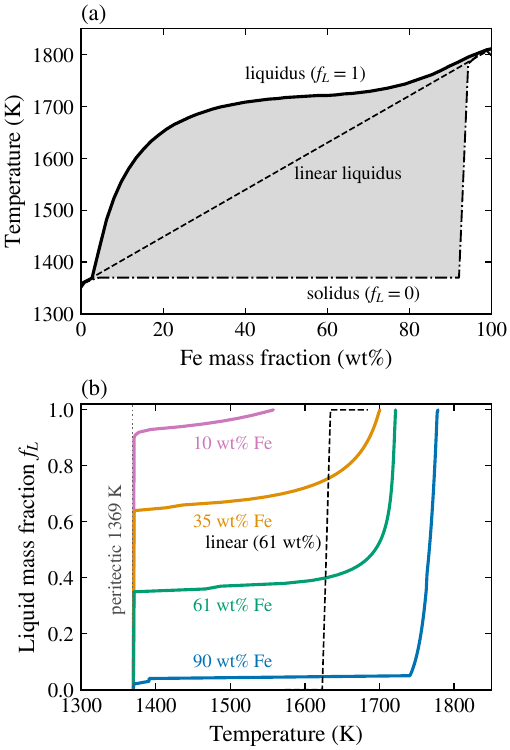}
\caption{Cu--Fe melting behavior from pycalphad and the MatCalc steel database. (a) Liquidus ($f_L = 1$) and solidus ($f_L = 0$) against the Fe mass fraction, with a linear liquidus (dashed). (b) Equilibrium liquid mass fraction against temperature for four Fe contents, with a linear solidus--liquidus ramp for 61\,wt\% Fe (dashed).}
\label{fig:calphad}
\end{figure}

Rather than assuming that the solidus and liquidus temperatures vary linearly with composition, the liquid fraction is obtained from CALPHAD-based equilibrium calculations. The steel is represented by pure Fe in the Cu\textendash Fe system, since its C content is low; its liquidus is thus 1811\,K. Equilibrium phase fractions of Cu--Fe were calculated with pycalphad~\cite{otis2017} and the MatCalc steel database (mc\_fe 2.059)~\cite{povoden2016} and tabulated as the temperature at which the lever-rule liquid mass fraction equals $f_L$, on 52 compositions and 101 liquid fractions. Equilibrium and Scheil solidification agree closely, because little Cu dissolves in solid Fe. The table reproduces the peritectic at 1369\,K and gives a liquidus of 1690--1699\,K at 30--34\,wt\% Fe, close to the about 1698\,K reported for the weld metal~\cite{soysal2016}. It differs from a linear model in two ways that affect where the metals solidify (Fig.~\ref{fig:calphad}). First, the liquidus lies more than 100\,K above the linear one at the weld-metal composition. Second, a Cu-rich alloy melts mostly at the single peritectic temperature (1369\,K). For example, about 65\% of the mass of an alloy with 35\,wt\% Fe becomes liquid at this temperature. Other properties are mixed linearly by mass fraction (Table~\ref{tab:props}), as is common in dissimilar-metal models~\cite{chouhan2026,chianese2023}.

\begin{table}[!htb]
\caption{Material properties~\cite{incropera2007,assael2010,assael2017,dinsdale1991} and model parameters.}
\label{tab:props}
\centering\small
\begin{tabular}{@{}lll@{}}
\toprule
Property & Steel & Cu \\
\midrule
Density, solid / liquid (kg/m$^3$) & 7870 / 7640 & 8940 / 8000 \\
Viscosity (Pa\,s) & 0.007 & 0.004 \\
Conductivity$^a$ (W/m\,K) & 49--26 / 30 & 398--345 / 165 \\
Specific heat$^a$ (J/kg\,K) & 452--938 / 824 & 385--450 / 495 \\
Latent heat (kJ/kg) & 247 & 205 \\
Solidus / liquidus (K) & \multicolumn{2}{c}{CALPHAD table, Fig.~\ref{fig:calphad}} \\
\midrule
Parameter & \multicolumn{2}{l}{Value} \\
\midrule
Lorentz force: current, radius & \multicolumn{2}{l}{60\,A, 2.35\,mm} \\
Liquid diffusivity $D_m$ & \multicolumn{2}{l}{$1.0\times10^{-8}$\,m$^2$/s} \\
Permeability constant $K_0$ & \multicolumn{2}{l}{$3.0\times10^{-9}$\,m$^2$} \\
Coherency solid fraction $f_{s,\mathrm{cr}}$ & \multicolumn{2}{l}{0.05} \\
Thermal expansion coefficient & \multicolumn{2}{l}{$5\times10^{-5}$\,K$^{-1}$} \\
\bottomrule
\multicolumn{3}{@{}l}{\footnotesize $^a$Solid, from 300\,K to the melting point (linear in $T$) / liquid.}
\end{tabular}
\end{table}

\begin{figure*}[!t]
\centering
\includegraphics[width=\textwidth]{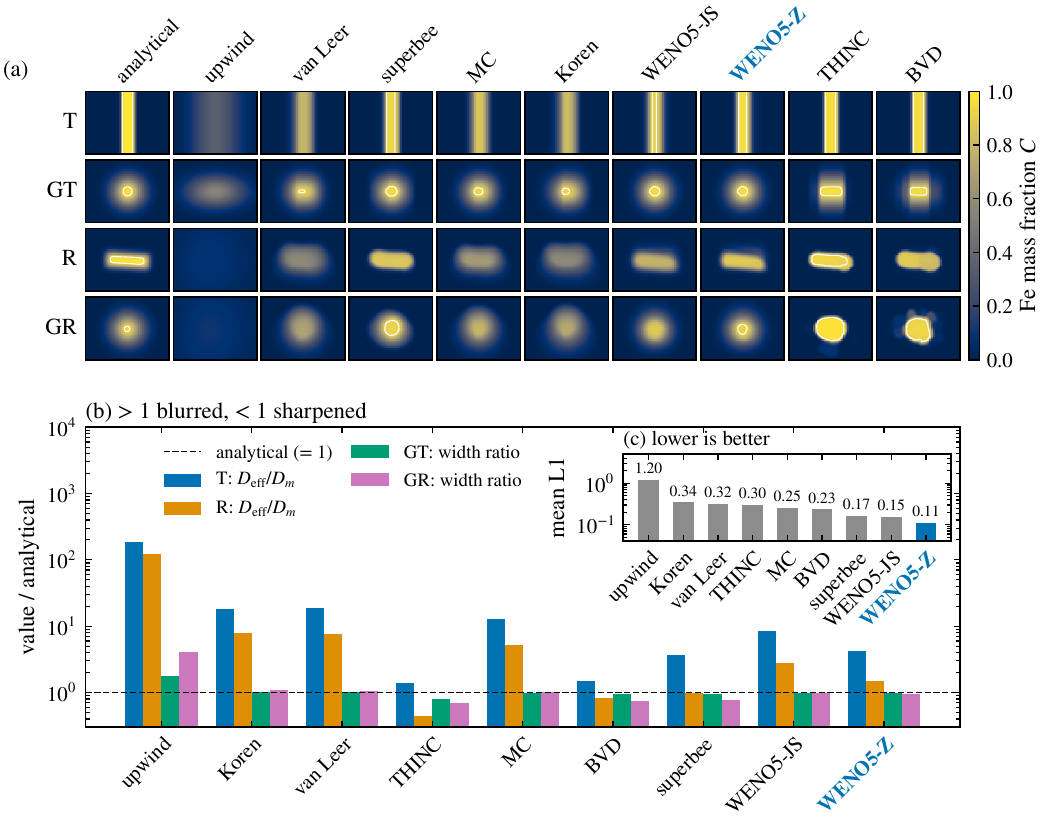}
\caption{Composition transport benchmark, 25\,\textmu m cells. (a) Fe mass fraction $C$ (1: steel, 0: Cu) at the end of all 36 cases; rows: tests (T: strip translated 2\,mm; GT: Gaussian translated 2\,mm; R: tongue rotated two turns; GR: Gaussian rotated two turns); columns: analytical solution and nine schemes; white line: $C = 0.9$. (b) Blur relative to the analytical value (log axis): $D_\mathrm{eff}/D_m$ for T and R, and Gaussian width over the analytical width for GT and GR; dashed line: analytical; above 1: blurred; below 1: sharpened. (c) Inset: L1 error, $\sum|C - C_\mathrm{an}|/\sum C_\mathrm{an}$ with the analytical solution, averaged over the four tests. In (b) and (c), schemes are ordered from the largest (left) to the smallest (right) mean L1 error. BVD: MUSCL--THINC--BVD.}
\label{fig:schemes}
\end{figure*}

\subsection{Composition transport benchmarks}

The convection term of Eq.~\eqref{eq:species} is discretized with nine schemes. These are the first-order upwind scheme, the total variation diminishing (TVD) limiters van Leer~\cite{vanleer1974}, superbee~\cite{roe1986}, MC~\cite{vanleer1977}, and Koren~\cite{koren1993}, WENO5 with the Jiang--Shu~\cite{jiang1996} and Z~\cite{borges2008} weights, and the interface-sharpening schemes THINC~\cite{xiao2005} and MUSCL--THINC--BVD~\cite{sun2016}. Each high-order scheme is added to an implicit upwind step (Crank\textendash Nicolson) as explicit antidiffusive fluxes, which flux-corrected transport (FCT) \cite{zalesak1979,kuzmin2002} limits so that $C$ stays within $[0, 1]$ and the Fe mass is conserved. The schemes are tested in the PHOENIX composition solver on a prescribed velocity field with all cells liquid, so that the analytical solution is the initial field moved by the flow and blurred only by $D_m = 1\times10^{-8}$\,m$^2$/s. A 200\,\textmu m wide steel strip is translated 2\,mm at 0.15\,m/s, and a $600 \times 200$\,\textmu m steel tongue is rotated two turns at a radius of 1\,mm. A smooth Gaussian profile (standard deviation 150\,\textmu m) is moved by both flows to check that a scheme does not sharpen mixed metal. The cells are 25\,\textmu m, as in the weld, and the time step is $6\times10^{-5}$\,s (Courant number 0.36). Numerical diffusion is measured by the effective diffusivity $D_\mathrm{eff}$ that best fits the analytical solution, and sharpening by the width of the computed Gaussian relative to the analytical one.

\subsection{Quasi-2D weld model}
\label{sec:model}

A fully 3D grid with 25\,\textmu m cells through the 1.2\,mm thickness would require about 7.4 million cells, which is prohibitive over the length of a weld. The weld is therefore modeled in plan view (Fig.~\ref{fig:setup}) on a $24 \times 10$\,mm domain of about 0.5 million cells, uniform at 25\,\textmu m along the pool path and graded elsewhere. The full 1.2 mm thickness is resolved by three graded cells of 100, 500, and 600 µm from the top surface. A single cell through the thickness would stop the flow at the no-slip bottom and leave no room for the return flow, so most of the weld would stay unmixed. The thin top cell carries the fast Marangoni flow and leaves room for the return flow below it, without which the flow at the steel wall reverses and creates a false steel-rich band.

The energy equation is solved in the enthalpy--porosity form~\cite{voller1987}:
\begin{equation}
\begin{split}
\frac{\partial(\rho h)}{\partial t} + \nabla\cdot(\rho\mathbf{u}h) &= \nabla\cdot\left(\frac{k}{c_p}\nabla h\right)\\
&\quad - \frac{\partial(\rho\,\Delta H)}{\partial t} - \nabla\cdot(\rho\mathbf{u}\,\Delta H),
\end{split} \label{eq:energy}
\end{equation}
where $h$ is the sensible enthalpy, $k$ the thermal conductivity, $c_p$ the specific heat, and $\Delta H = f_L L$ the latent heat content, with $f_L$ from the CALPHAD table and the latent heat $L$ mixed by mass fraction. The last two terms store latent heat where metal melts and release it where it freezes, also where the flow carries liquid into colder metal. The arc heats the top surface,
\begin{equation}
k\frac{\partial T}{\partial z} = \frac{2\eta P}{\pi r_b^2}\,e^{-2r^2/r_b^2} - h_c(T - T_\infty) - \varepsilon\sigma_\mathrm{SB}(T^4 - T_\infty^4), \label{eq:arc}
\end{equation}
where $P = 570$\,W is the arc power (60\,A at 9.5\,V), $\eta$ the efficiency, $r_b$ the radius, $r$ the distance from the arc center, $h_c = 10$\,W/m$^2$K the convection coefficient, $\varepsilon = 0.3$ the emissivity, and $\sigma_\mathrm{SB}$ the Stefan--Boltzmann constant. The other faces lose heat by convection. Because the domain is a small part of the 150\,mm long sheets, its initial and side-wall temperatures are taken from a depth-averaged model of the whole sheets heated by the same arc. Since three cells cannot resolve heat flow through the thickness, the efficiency $\eta = 0.86$, the radius $r_b = 1.92$\,mm, and the arc position (0.41\,mm from the joint into the Cu) were chosen so that the computed weld matches the measured melted width. In the top cell, the width is within 9\% of the measured 3.65\,mm, and the standard deviation of Fe across the weld lies within the measured 11\,$\pm$\,3\,wt\% with 5 and 10\% Marangoni stress. With the reported electrode offset of 1.5\,mm toward the Cu~\cite{soysal2016}, no steel melts in the simulation. We hypothesize that the effective heat source lay closer to the joint than the electrode, for example because of magnetic arc blow, which deflects a direct-current arc toward the ferromagnetic side of a dissimilar joint~\cite{li2024bias}.

 The equations are solved by the finite-volume method with the SIMPLE algorithm for 7\,s with a time step of $6\times10^{-5}$\,s, which keeps the Courant number below 1 up to the highest speed found in cases 1\textendash 4 (220\,mm/s). The composition is transported with WENO5-Z and FCT (Sec.~\ref{sec:benchmark}). Each case of about $1.2\times10^5$ time steps takes about 15\,h on an NVIDIA RTX PRO 6000 GPU, with two cases running at once.

\begin{figure*}[!t]
\centering
\includegraphics[width=\textwidth]{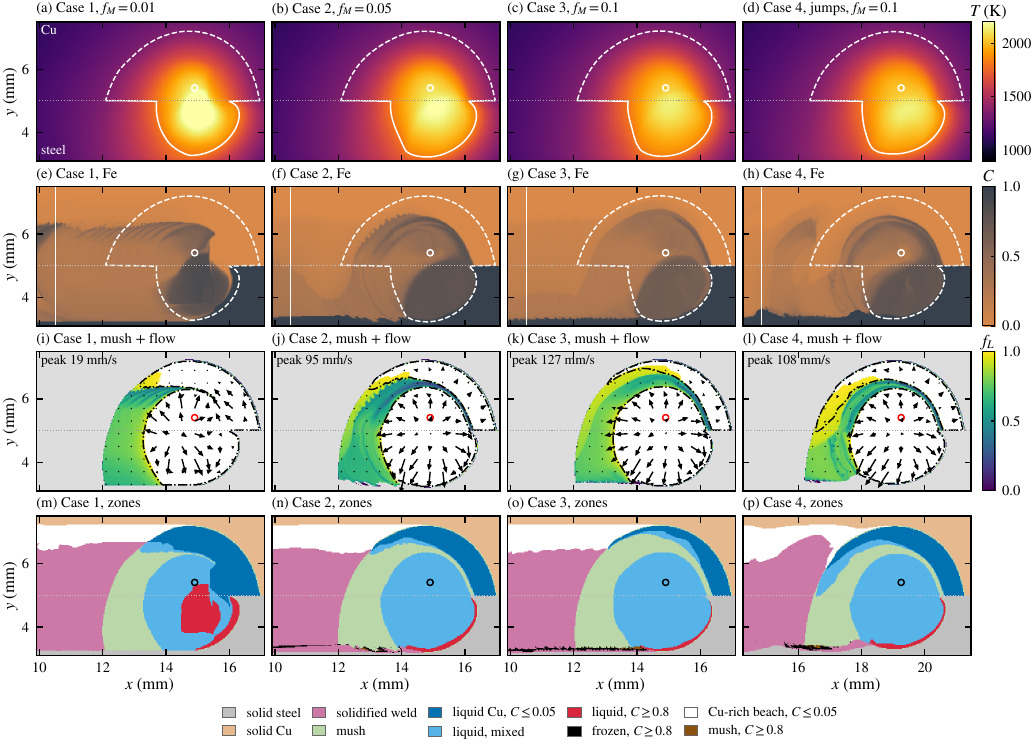}
\caption{Weld cases 1--4 (columns) at $t = 6.9$\,s, in the top cell (0\textendash 0.1\,mm below the surface), which is compared with the EPMA line scan; circle: arc center; dotted line: joint. (a)--(d) Temperature; white lines: Fe liquidus, 1811\,K (solid, steel side), and Cu liquidus, 1358\,K (dashed, Cu side), which bound the melted base metal. (e)--(h) Fe mass fraction $C$ (0: Cu, 1: steel); dashed: the same liquidus lines; white vertical solid line: section of Fig.~\ref{fig:epma}. (i)--(l) Mushy zone and flow; grey: solid; white: fully liquid; color: liquid fraction $f_L$ in the mushy zone; dash-dot line: $f_L = 1 - f_{s,\mathrm{cr}}$, outside which the flow is stopped; arrows: flow in this cell, scaled in each panel so that 0.4\,mm corresponds to the 90th percentile of the speed, with the peak speed given. (m)--(p) Zones: flowing liquid ($f_L > 1 - f_{s,\mathrm{cr}}$), mushy zone with the flow stopped ($0.01 < f_L \le 1 - f_{s,\mathrm{cr}}$), and solidified weld; steel-rich: $C \ge 0.8$, called frozen once solid; liquid Cu and Cu-rich beach: unmixed Cu ($C \le 0.05$), liquid or solidified.}
\label{fig:weld}
\end{figure*}

\begin{figure}[!htb]
\centering
\includegraphics[width=\columnwidth]{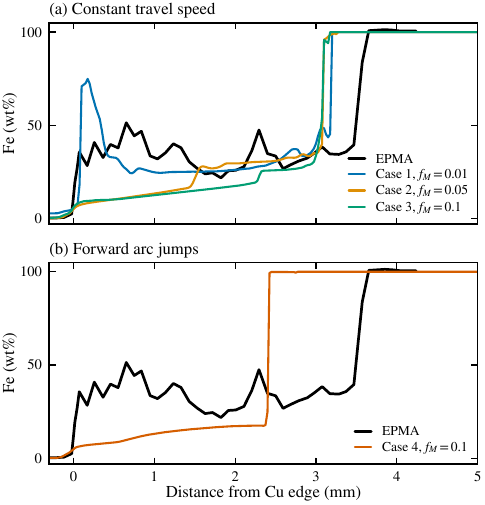}
\caption{Fe across the solidified weld 4.4\,mm behind the arc, in the top cell, at $t = 6.9$\,s, from the Cu-side weld edge, with the EPMA line scan of Soysal et al.~\cite{soysal2016}, taken 0.35\,mm below the surface. (a) Constant travel speed, cases 1--3; (b) 1.5\,mm forward arc jumps, case 4.}
\label{fig:epma}
\end{figure}

\subsection{Weld cases}
\label{sec:cases}

\begin{table}[!htb]
\caption{Weld cases. In case 4, the arc moves at 1\,mm/s and jumps 1.5\,mm forward three times, at 3.45--3.50, 4.95--5.00, and 6.45--6.50\,s. Its mean speed is given over one jump period.}
\label{tab:cases}
\centering\small\setlength{\tabcolsep}{4pt}
\begin{tabular*}{\columnwidth}{@{\extracolsep{\fill}}clcccc@{}}
\toprule
Case & Arc motion & \begin{tabular}[b]{@{}c@{}}Mean speed\\(mm/s)\end{tabular} & \begin{tabular}[b]{@{}c@{}}Amplitude\\(mm)\end{tabular} & \begin{tabular}[b]{@{}c@{}}Period\\(s)\end{tabular} & $f_M$ \\
\midrule
1 & Constant speed & 1 & -- & -- & 0.01 \\
2 & Constant speed & 1 & -- & -- & 0.05 \\
3 & Constant speed & 1 & -- & -- & 0.1 \\
4 & Jumps along weld & 1.97 & 1.5 & 1.5 & 0.1 \\
\bottomrule
\end{tabular*}
\end{table}

The simulated cases are listed in Table~\ref{tab:cases}. Cases 1--3 test whether a weld at constant speed can form a Fe-rich peninsula. In these cases, the arc travels at a constant 1\,mm/s. The Marangoni factor $f_M$ of Eq.~\eqref{eq:marangoni} is raised from 0.01 to 0.1, so that the Marangoni stress is 1\textendash 10\% of its measured value. These cases are hereafter referred to by this percentage, e.g., 1\% Marangoni stress. In addition, a baseline case with the full measured Marangoni stress ($f_M = 1$) was simulated. Since its strong flow mixes the swept steel before it freezes, no Fe-rich peninsula forms, so this case is not included in Table~\ref{tab:cases} or the figures. Case 4 represents unsteady motion of the manual torch at $f_M = 0.1$. Soysal et al.\ report no circular or back-and-forth motion of the torch~\cite{soysal2016}. The forward jumps of case 4 therefore represent unintended slips of the hand-held torch. Since the jumps go forward only, they raise the mean travel speed over each jump period to about 2\,mm/s.

The solidified weld at $x > 10$\,mm, after the start-up region where the melt pool is still growing, is used to evaluate the weld width, the mean Fe content, the standard deviation of Fe across the weld, and the Cu-rich beach width. Since Soysal et al.\ do not state these values in their text, we read them from their figures. The melted width of 3.65\,mm and the Fe profile come from the digitized EPMA scan, about 0.35\,mm below the surface. Since the original joint line is not visible in the cross-section, the width of melted steel, 1.45\,mm, is estimated from the mean Fe content of the weld metal and the densities of the two metals. The scan gives a standard deviation of Fe of 11\,wt\%, to which we assign $\pm 3$\,wt\% since it is a single scan. The Cu-rich beach width, 116--299\,\textmu m, was read at ten depths on their weld cross-section. Since the model has only three cells through the thickness, the flow below the top cell is represented only coarsely by a single 500 µm cell. The top cell (0\textendash 0.1 mm), which carries the Marangoni flow that mixes the weld, is therefore compared with the EPMA scan taken 0.35 mm below the surface. All results below are taken in the top cell. The Fe profile across the weld is taken on sections 4\textendash 5 mm behind the arc. The mean and standard deviation are taken over the weld cells (5--95\,wt\% Fe). The computed and measured lines are both plotted from the Cu-side weld edge, the first point with more than 5\,wt\% Fe, so that their origins line up. Metal with $C \ge 0.8$ is called steel-rich. A Fe-rich peninsula is steel swept off the steel wall that freezes before it mixes. It is counted as solidified steel-rich metal ($C$ of 0.8--0.97) more than 0.1\,mm from the unmelted steel ($C \ge 0.97$) in cells that held mixed weld liquid ($C < 0.75$) earlier. This ensures that the steel arrived there by flow and did not melt in place.

\section{Results and Discussion}

\subsection{Composition transport benchmark}
\label{sec:benchmark}

Fig.~\ref{fig:schemes} compares the nine schemes. The upwind scheme gives $D_\mathrm{eff}/D_m = 187$ for the translated strip, equal to the estimate $u\Delta x/(2D_m) = 187.5$, and leaves a tongue peak of only 0.09 after two turns. The TVD limiters cut the numerical diffusion by an order of magnitude, but van Leer, MC, and Koren still give $D_\mathrm{eff}/D_m$ of 5--19, so no nearly pure steel ($C \ge 0.9$) survives in the tongue. THINC and MUSCL--THINC--BVD keep the strip and tongue sharpest ($D_\mathrm{eff}/D_m$ of 0.4--1.5) but also steepen the smooth Gaussians to 70--95\% of the analytical width (Fig.~\ref{fig:schemes}b). This would create unmixed layers in already mixed metal, and superbee behaves likewise. WENO5-Z gives the best balance, with $D_\mathrm{eff}/D_m$ of 1.5--4.2 on the sharp tests and widths within 4\% of analytical on the smooth ones. As a result, it has the smallest mean L1 error over the four tests, 0.11, compared with 0.15 for WENO5-JS and 0.23--0.30 for BVD and THINC. For all schemes except upwind, the Fe mass changes by less than $2\times10^{-6}$. WENO5-Z with FCT is therefore used for the weld simulations. This provides a guideline for composition transport in melt-pool-scale thermal-fluid models. A low-numerical-diffusion scheme such as WENO5-Z keeps unmixed layers, whereas interface-sharpening schemes should be avoided where metal mixes.

The peak flow speed in the weld rises from 19 mm/s with 1\% Marangoni stress to 127 mm/s with 10\% (Sec.~{\ref{sec:steady}}). The cell P\'eclet number, $\mathrm{Pe}_\Delta = u\Delta x/D_m$, compares transport by the flow across one cell with diffusion{\cite{patankar1980}}. It is thus 50\textendash 320 across the cases, so the first-order upwind scheme would add a numerical diffusivity of 25\textendash 160 times $D_m${\cite{bidadi2014}}. This is why a low-numerical-diffusion scheme is needed to keep unmixed liquid in the weld. The P\'eclet number based on the width of the region above the Fe liquidus, $\mathrm{Pe} = uW/D_m${\cite{bird2002}} with $W = 2.8$\textendash 3.0\,mm (Sec.~{\ref{sec:steady}}), is above $5\times10^3$ even with 1\% Marangoni stress. Fe is thus transported almost entirely by the flow.

\subsection{Arc welding at a constant travel speed}
\label{sec:steady}

Fig.~\ref{fig:weld} shows the four cases at $t = 6.9$\,s. Each column is one case, and the four rows show different fields in the top cell. In the first row, the temperature is indicated by the color, and the white lines mark where the base metals melt: the Fe liquidus (1811\,K, solid line) on the steel side and the Cu liquidus (1358\,K, dashed line) on the Cu side. Since the liquidus of the mixed weld metal depends on its Fe content (Fig.~{\ref{fig:calphad}}), these lines bound the melted base metal, not the freezing front of the mixed weld. The second row shows the Fe mass fraction $C$, with the same lines dashed, and the white vertical solid line marks the section of Fig.~\ref{fig:epma}. The third row shows the mushy zone and the flow, with fully liquid metal shown in white. The fourth row classifies each cell as solid base metal, flowing liquid, mushy zone with the flow stopped, or solidified weld. Within these classes, metal with $C \ge 0.8$ is classified as steel-rich. Unmixed Cu ($C \le 0.05$) is labeled ``liquid Cu'' while it is liquid and ``Cu-rich beach'' once it has solidified. In this work, solidification and freezing are distinguished. \emph{Solidification} denotes the general transition from liquid to solid. Following Soysal et al.{\cite{soysal2016}}, \emph{freezing} denotes the transition of steel-rich liquid to solid before it mixes with the weld liquid. This occurs when the liquid is carried into the mushy zone, where it lies below its own liquidus and the flow is slow. Steel-rich metal formed in this way is termed frozen. The peak speed $u$ rises from 19 to 127 mm/s as $f_M$ rises from 0.01 to 0.1 (cases 1\textendash 3). The weld in the top cell is 3.93\textendash 3.99 mm wide, 8\textendash 9\% wider than the measured 3.65 mm{\cite{soysal2016}}. In all cases, the pool cools below the Fe liquidus (1811 K) within 1.19\textendash 1.24 mm behind the arc (Fig.~{\ref{fig:weld}}a\textendash d). Since the temperature coefficient of surface tension is negative, the flow in the top cell runs outward from the hot arc center toward the pool edge (Fig.~{\ref{fig:weld}}i\textendash l). At the steel wall, the outward flow turns and runs backward along the wall, carrying melted steel toward the rear of the pool. Behind the arc, the pool is trailed by a mushy zone about 2\,mm long, in which the solid fraction exceeds $f_{s,\mathrm{cr}}$ and the flow is stopped. Steel-rich liquid that reaches this zone thus freezes without further mixing.

In dissimilar-filler welding of Al alloys, Dong et al.{\cite{dong2022}} showed that the filler and base metal mix near the front of the weld pool, whereas solidification limits mixing farther back. The same competition applies to the two base metals here. In order to quantify it, we define a mixing number,
\begin{equation}
N = \frac{t_s}{t_\mathrm{mix}} = \frac{\ell_s/V}{W/u} = \frac{\ell_s\,u}{V\,W}, \label{eq:mixing}
\end{equation}
where $\ell_s$ is the distance from the arc center back to the rear end of the region above the Fe liquidus (1811 K), $V$ the travel speed, and $t_s = \ell_s/V$ the time a point stays above the Fe liquidus after the arc has passed it. Ahead of the arc, the pool heats up and the steel wall melts; behind it, the pool cools, so $t_s$ is the time left for mixing before steel-rich liquid can freeze. The whole melt pool is not used, since most of its length behind this region is in the mushy zone, where steel-rich liquid is below its own liquidus and the flow is stopped. The mixing time $t_\mathrm{mix} = W/u$ is the time the flow, with peak speed $u$, needs to cross the region above the Fe liquidus, whose width across the weld at the arc is $W$. $N$ thus counts how often the flow turns over the region where steel stays liquid while steel-rich liquid can stay liquid. It increases linearly with the flow speed and the length of the hot region behind the arc, and decreases with the travel speed. Here, $\ell_s$, $W$, and $u$ are taken in the top cell, where the Marangoni flow is fastest, with $W = 2.8$\textendash 3.0\,mm and $V = 1$ mm/s. The mixing number is 8, 39, and 52 with 1, 5, and 10\% Marangoni stress (cases 1\textendash 3), and 125 with the full stress. A large $N$ means that swept steel is mixed before it freezes. However, $N$ does not account for how hot the swept steel is. Since a stronger flow carries heat from the hot pool center to its edge, it also cools the steel side, so that swept steel reaches its own liquidus sooner.

In order to quantify this effect, we define a dimensionless superheat,
\begin{equation}
\Theta = \frac{T_s - T_{L,\mathrm{Fe}}}{T_{L,\mathrm{Fe}} - T_{L,w}}, \label{eq:superheat}
\end{equation}
where $T_s$ is the mean temperature of the flowing liquid on the steel side of the joint within 1 mm of the arc along the weld, $T_{L,\mathrm{Fe}} = 1811$ K the Fe liquidus, and $T_{L,w} \approx 1700$ K the liquidus of the mixed weld metal (Fig.~{\ref{fig:calphad}}). $\Theta$ thus represents the superheat of the steel-side liquid in units of the gap between the two liquidus temperatures. A large $\Theta$ means that swept steel stays liquid long after it leaves the wall, whereas a small $\Theta$ means that it reaches its own liquidus soon after it meets the cooler weld liquid.

As the Marangoni stress rises from 1 to 10\% (cases 1\textendash 3), $N$ rises from 8 to 52, while $\Theta$ falls from 2.1 to 1.8 and 1.5. With 1\% Marangoni stress (case 1), the steel-side liquid is the hottest, at 2040 K ($\Theta = 2.1$), and its speed near the steel wall is only 8 mm/s. Steel-rich liquid ($C \ge 0.8$) thus stays near the wall where it melted (Fig.~{\ref{fig:weld}}m) and falls below $C = 0.8$ within 0.44 mm behind the arc, long before it reaches the rear end of the region above the Fe liquidus at 1.19 mm. As a result, no swept steel freezes, and only partly mixed metal ($C$ of 0.6\textendash 0.8) remains, 0.10 mm$^2$ per mm of weld. With 10\% (case 3), the steel-side liquid is 66 K cooler ($\Theta = 1.5$), and its speed near the steel wall is 58 mm/s. The flow carries steel backward along the wall into the mushy zone behind the arc, where the flow is stopped. Part of this steel thus freezes before it mixes, amounting to 0.024 mm$^2$ per mm of weld within 0.18 mm of the wall (Fig.~{\ref{fig:weld}}o). This Fe-rich peninsula forms steadily along the weld. With 5\% (case 2, $\Theta = 1.8$), it is intermittent: 0.020 mm$^2$ per mm on average, with stretches of weld that contain almost none. Thus, a steady Fe-rich peninsula forms for $\Theta$ of about 1.5, an intermittent one for $\Theta$ of about 1.8, and none for $\Theta$ of about 2.

With the full measured stress (baseline), the speed near the steel wall reaches 146 mm/s, and $N = 125$. Although the steel side is then the coolest of all cases ($\Theta = 0.9$), the flow mixes swept steel before it freezes, and no Fe-rich peninsula forms. The weld is almost fully mixed, with a standard deviation of Fe across the weld of only 1\textendash 2 wt\%. A Fe-rich peninsula thus forms within a window, in which $\Theta$ is low enough for swept steel to freeze quickly and $N$ is small enough that it is not mixed first. Since a stronger Marangoni flow lowers $\Theta$ but raises $N$, this window lies at an intermediate stress, about 10\% of the measured value here. Between 4 and 5 mm behind the arc, the standard deviation of Fe across the weld is 8\textendash 19, 10\textendash 13, and 7\textendash 14 wt\% in cases 1\textendash 3. With 5 and 10\% Marangoni stress, it lies within or near the measured 11\,$\pm$\,3 wt\%, whereas with 1\% it is wider. However, the mean Fe content is 33, 22, and 18 wt\%, below the measured 36 wt\%, so the Fe lines differ from the EPMA scan by 13\textendash 21 wt\% on average (Fig.~{\ref{fig:epma}}a).

A Cu-rich beach forms in all four cases, and the simulations show how. Across the weld at the arc, the flowing weld liquid contains 25\textendash 50\,wt\% Fe. It ends at about 1700\,K, which is close to the liquidus of the mixed weld metal (Fig.~{\ref{fig:calphad}}). Below this temperature, the weld metal forms a mushy zone in which the flow is stopped. This mushy zone is still partly liquid, since the mixed metal fully solidifies only at the peritectic (1369\,K). It ends where, at 1400\textendash 1550\,K, the composition changes to nearly pure Cu ($C \le 0.05$). Since this temperature is above the Cu liquidus, the Cu that melted there stays liquid, in a layer 0.1\textendash 0.4\,mm wide on the top surface (Fig.~{\ref{fig:weld}}m\textendash p). Since the mushy zone separates this liquid Cu from the flowing weld liquid, the flow cannot reach it, and it solidifies as the Cu-rich beach once it cools below the Cu liquidus behind the arc. Thus, weld liquid that moves toward the colder Cu layer solidifies before it mixes with the Cu, which is consistent with the unmixed Cu layer in the hypothesized mechanism of Soysal et al.{\cite{soysal2016}}. The intrusions that make the measured beach irregular are not reproduced. However, the beach is much thicker than measured. In the top cell, it is 590\textendash 750\,\textmu m wide in cases 1\textendash 4, against the measured 116--299\,\textmu m~\cite{soysal2016}. In case 4, it also varies from 125 to 1250\,\textmu m along the weld. Several simplifications might cause this deviation, such as the chosen arc position 0.41\,mm into the Cu, the three cells through the thickness, and the unknown O and S contents. The Cu-rich beach is thus not examined further in this work.

\subsection{Arc welding with forward arc jumps}

In manual GTAW, the travel speed of the hand-held torch fluctuates around its set value due to natural hand shaking{\cite{chen2015}}. Case 4 represents such surges in a simplified form. The arc travels at 1\,mm/s and suddenly moves 1.5\,mm forward every 1.5\,s (termed an arc jump). With these jumps and 10\% Marangoni stress (case 4), each jump suddenly melts a pocket of steel-rich liquid at the wall. Owing to the doubled mean travel speed over each jump period, the jumping arc puts about half the heat per unit length into the weld. However, the top cell is nearly as hot as with a constant-speed arc at the same Marangoni stress (case 3), with a peak of 2148 against 2142 K, and steel stays liquid 1.21 against 1.19 mm behind the arc. As a result, $N = 46$ and $\Theta = 1.6$, close to the 52 and 1.5 of case 3. For case 4, $N$ is evaluated at $t = 6.9$ s, 0.4 s after the last jump. It uses the speed between jumps ($V = 1$ mm/s) and the peak flow speed ($u = 108$ mm/s). Part of the swept steel thus freezes before it mixes, 0.022 mm$^2$ per mm of weld within 0.28 mm of the wall (Fig.~{\ref{fig:weld}}p), about as much as the 0.024 mm$^2$ per mm of case 3. The jumps thus do not enlarge the Fe-rich peninsula that the flow with 10\% Marangoni stress already forms.

The standard deviation of Fe is 3\textendash 10 wt\% with an average of 6 wt\%, below the measured range, and the mean Fe content is 14 wt\% (Fig.~{\ref{fig:epma}}b). The Fe line with jumps thus differs from the EPMA scan by 29 wt\% on average, which is more than with the constant-speed arc. The jumps therefore do not improve the agreement with the measured weld.

Thus, a Fe-rich peninsula forms in cases 2 (intermittently), 3, and 4. The constant-speed arc with 10\% Marangoni stress gives both a steady Fe-rich peninsula and the measured spread of Fe across the weld (case 3), whereas, at 10\% Marangoni stress, the arc jumps neither enlarge the Fe-rich peninsula nor improve the spread. The arc jumps are thus not required for the Fe-rich peninsula. Instead, it requires an intermediate Marangoni stress, about 10\% of its measured value, which O and S in the base metals might cause. With 1\%, the steel-side liquid is about 230 K above the Fe liquidus ($\Theta = 2.1$), so the steel mixes where it melts. With the full stress, $N = 125$, so the flow mixes the steel before it freezes. With 5\% Marangoni stress, near the edge of this window, the Fe-rich peninsula forms only in stretches of the weld, which is consistent with the observation of Soysal et al. that Fe-rich peninsulas do not form everywhere along the weld{\cite{soysal2016}}. In practice, this means that unmixed steel zones form when the steel-side liquid is about 165 K above its liquidus and the flow is not fast enough to mix swept steel before it freezes. This may guide how to avoid them in dissimilar-metal welds and deposits.

It is worth noting that the Fe-rich peninsulas found here are small and lie within 0.3\,mm of the steel wall. Because three cells cannot resolve the vertical flow, the model cannot carry steel-rich liquid down the steel wall or along the pool bottom, which might enlarge the Fe-rich peninsula. In addition, the frozen steel-rich metal is on average about 24 \textmu m wide, about one cell, so its size is at the resolution limit of the grid. In addition, the top cell contains less Fe than measured (14\textendash 33 against 36 wt\%), which might be related to the heat source position 0.41 mm into the Cu. The size and shape of the Fe-rich peninsula should thus be quantified with a 3D model in future work.

\FloatBarrier
\section{Conclusion}

A quasi-2D melt-pool-scale thermal-fluid model with CALPHAD thermodynamics and WENO5-Z with FCT, which has the smallest error of nine advection schemes, was used to test the hypothesized formation mechanism of the Fe-rich peninsula and the Cu-rich beach in Cu\textendash steel dissimilar GTAW. A steady Fe-rich peninsula forms only with 10\% Marangoni stress ($N = 52$), where the steel-side liquid is about 165 K above the Fe liquidus and the flow does not mix swept steel before it freezes. With 1\%, the hotter steel mixes where it melts. With the full stress, the flow mixes it first. Forward arc jumps at 10\% Marangoni stress do not enlarge it, so they are not required. A Cu-rich beach forms in all cases, since the mushy zone of the weld metal cuts the melted Cu off from the flow.

\section*{Acknowledgements}

This work was supported by the National Science Foundation under CAREER Award No. CMMI-2541585. The authors gratefully acknowledge the published experimental work of Tayfun Soysal, Sindo Kou, Daniel Tat, and Timotius Pasang on macrosegregation in dissimilar-metal fusion welding, which provided the weld micrographs, EPMA composition data, and hypothesized formation mechanism examined in this study.

\bibliographystyle{asmeconf}
\bibliography{asme2e}

\end{document}